\pdfoutput=1
\RequirePackage{fix-cm}
\documentclass[reprint,aps,prl,twocolumn,superscriptaddress,amsmath,amssymb,floatfix]{revtex4-2}

\usepackage{graphicx}
\usepackage{bm}
\usepackage{microtype}
\usepackage{hyperref}
\hypersetup{colorlinks=true,linkcolor=blue,citecolor=blue,urlcolor=blue}
\DeclareMathSizes{10}{10}{7}{6.2}
\DeclareMathSizes{9}{9}{6.5}{6.2}
\DeclareMathSizes{8}{8}{6.3}{6.2}
\DeclareMathSizes{7}{7}{6.2}{6.2}
\begin{document}

\title{Unified Second-Order Differential Closure for Mean Velocity, Reynolds Stresses, and Wall Shear in Turbulent Boundary Layers}

\author{Qi Gao}
\email{qigao@zju.edu.cn}
\affiliation{School of Aeronautics and Astronautics, Zhejiang University, Hangzhou 310027, China}
\affiliation{State Key Laboratory of Transvascular Implantation Devices, Transvascular Implantation Devices Research Institute, Hangzhou 310009, China}

\date{\today}

\begin{abstract}
Mean velocity, Reynolds stresses, and wall shear in moderate-pressure-gradient turbulent boundary layers are often needed from edge data. A 32-parameter second-order closure in $\mathit{Re}_\delta=U_e\delta_e/\nu$ and $\Pi_g=\delta_e g_x/U_e^2$ ($g_x=\rho^{-1}\mathrm{d}P_e/\mathrm{d}x$) predicts all three. Across 438 profiles, it gives the lowest mean friction error of nine four-input models on 55 held-out simulations ($5.91\%$, median $3.17\%$) and $1.8$--$3.7$ times lower streamwise and wall-normal stress errors than $k$-type adapters. Wind-tunnel errors reflect overlap-slope loss, and signed friction error tracks shape-factor lag ($r=0.95$, 209 cases).
\end{abstract}

\maketitle

\emph{Introduction.}---Predicting mean velocity, Reynolds stresses, and wall shear $\tau_w$ across moderate favorable, zero, and adverse pressure gradients (FPGs, ZPGs, APGs) remains open~\cite{Clauser1954,Coles1956,Mellor1966,Pope2000,Vinuesa2016,Maciel2018,Devenport2022,Wei2023}. Single-station data supply edge speed $U_e$, thickness $\delta_e$ ($\delta_{99}$ or $\delta_{99.5}$)~\cite{Griffin2021}, kinematic pressure gradient (PG) $g_x=\rho^{-1}\mathrm{d}P_e/\mathrm{d}x$, and viscosity $\nu=\mu/\rho$, leaving friction speed $u_\tau=\sqrt{|\tau_w|/\rho}$ unknown. Because PG history modifies wakes~\cite{Bobke2017,Devenport2022,Zarei2026a}, $(U_e, \delta_e, g_x, \nu)$ defines a quasi-equilibrium projection for turbulent boundary layers (TBLs). Across inner and logarithmic layers, slowly evolving TBLs exhibit three-dimensional (3D) ordering $\overline{u'^2}>\overline{w'^2}>\overline{v'^2}$~\cite{Townsend1976,Pope2000,Sillero2013} and $U^+=y^++\frac{1}{2}p^+(y^+)^2+\mathcal{O}(y^{+4})$ ($y^+=y u_\tau/\nu$, $U^+=U/u_\tau$, $p^+=\nu g_x/u_\tau^3$)~\cite{Spalart1986,Nickels2004}, bending $U^+$ downward in FPGs ($p^+<0$) and amplifying wakes in APGs ($p^+>0$)~\cite{Bradshaw1967,Bobke2017,Rkein2023,Shu2026,Zarei2026a}.

Single-station models divide across partial tasks when history and $u_\tau$ are unknown~\cite{Pope2000,Bose2018}. Skin-friction laws~\cite{Ludwieg1950,Drela1987} predict scalar $C_f$ from $(H_{12}, \mathit{Re}_\theta)$, requiring integrals unavailable from $(U_e, \delta_e, g_x, \nu)$ without $U(y)$ or stresses. Composite laws~\cite{Coles1956,Nickels2004,Chauhan2009,Zarei2026b} fit $U(y)$ without stresses. Eddy-viscosity models~\cite{Prandtl1925,VanDriest1956,Cebeci1974,Baldwin1978,Spalart1994,Menter1994,Subrahmanyam2022} integrate shear upward, overshooting $U_e$ in FPGs or drifting in APGs with $\frac{2}{3}k$ normal stresses. Explicit algebraic Reynolds-stress models (EARSMs)~\cite{Wallin2000} on a Shear Stress Transport (SST) $\omega$-adapter miss buffer $\overline{u'^2}$ peaks. Multilayer~\cite{Bi2026} and disequilibrating~\cite{Shu2026} laws require $(u_\tau, p^+, \beta, \delta^+, \tau_{\max}^+)$ or history. Wall-modeled large-eddy simulation (WMLES) laws~\cite{Spalding1961,Cabot2000,Duprat2011,Kawai2012,Park2014,Yang2024} estimate $\tau_w$ at $y_1\ll\delta_e$ without wakes, and Cebeci damping turns singular near $\tau_w\to 0$~\cite{Cebeci1974}, motivating reversed-flow wall laws across $\tau_w\le 0$~\cite{Kim2026}.

\begin{figure*}[t]
\centering
\includegraphics[width=0.99\textwidth]{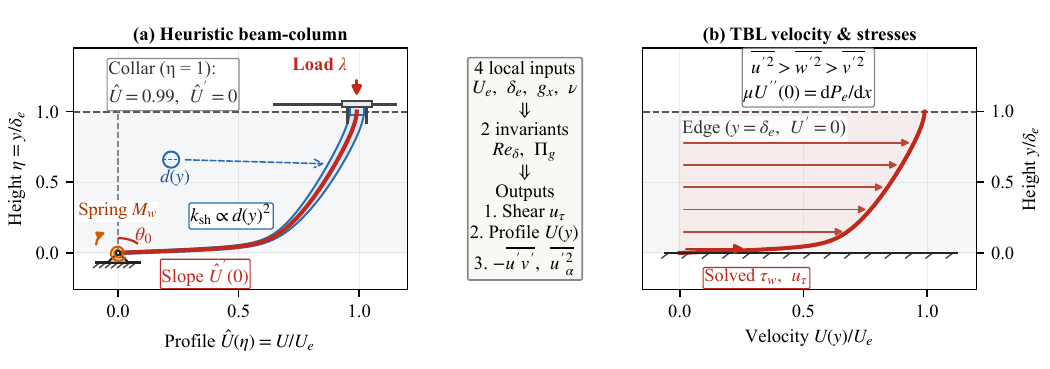}
\caption{Heuristic motivation and operator structure: (a)~variable-diameter beam-column with base moment $M_w(\Pi_g)$ and collar at $\eta=1$, and (b)~four-input TBL velocity and diagnostic 3D stress closure ($N=880$ JHTDB-x638).}
\label{fig:schematic}
\end{figure*}

Motivated heuristically by beam-column bending with an odd base moment (Fig.~\ref{fig:schematic}, Supplemental Table~S-I), this Letter formulates a unified moderate-FPG/ZPG/APG closure from $(U_e, \delta_e, g_x, \nu)$ coupling $\tau_w$, $U(y)$, and a 3D stress template with a near-wall model. A boundary-value problem (BVP) on $[0, \delta_e]$ closes two constants, $\lambda$, and $u_\tau$ via $U(0)=0$, $\nu U'(0)=\tau_w/\rho$, $U(\delta_e)=U_{\mathrm{edge}}$ ($0.990/0.995\,U_e$), and $U'(\delta_e)=0$, giving $\mu U''(0)=\mathrm{d}P_e/\mathrm{d}x$ ($U'''(0)\neq 0$). All 32 parameters (14 BVP, eight stress, 10 near-wall, Supplemental Table~S-IV) are fitted once on 12 cases (Johns Hopkins [JHTDB]-x638, three Spalart FPGs~\cite{Spalart1986}, eight KTH APGs~\cite{Bobke2017}), plus five Coles targets ($\mathit{Re}_\tau\le 1.24\times 10^5$) fixing $(c_{\psi,\mathit{Re}}, \mathit{Re}_{\psi,0})$.

With frozen parameters (426 held-out [HO]), 438 profiles across 25 direct numerical simulation (DNS), wall-resolved LES, and wind-tunnel archives form three cohorts and out-of-scope (OOS-G1--G4, e.g., extreme-PG OOS-G3a) tiers (Supplemental~\cite{SuppMat} Sec.~II, Fig.~S4, Tables~S-II, S-IX, S-X). First, integral- and $\tau_w$-free Scheme~D selects 206 planar low-turbulence cases (71 DNS/LES [59 HO] with Case~E up to $\beta=171.2$~\cite{Coleman2021}, 135 experiments, 0 separated) from declared turbulent archives (excluding transition~\cite{Savill1993}) via retrospectively chosen $(\mathit{Re}_\delta, |\Pi_g|, \Gamma_\Pi)$ cuts ($\Gamma_\Pi\equiv\delta_e|\mathrm{d}\Pi_g/\mathrm{d}x|$, zero on single-station runs). Second, Scheme~C retains 202 planar attached moderate-PG cases (67 DNS/LES [55 HO], 135 experiments) passing retrospective Gates G1--G3 and $\Gamma_\Pi$ without shape-factor filtering. Third, quasi-equilibrium Scheme~A (Gate~G4) restricts Scheme~C to $|\mathcal{L}_H|\le 0.12$ off a Mellor--Gibson locus~\cite{Mellor1966,Chauhan2009} via $(H_{12}, \mathit{Re}_\theta)$, retaining 132 cases across 20 archives (57 DNS/LES [46 HO], 75 experiments up to $\mathit{Re}_\tau=72{,}541$, 77 OOS-G4, cal.\ M18-IDX1356 at $+0.129$).

\begin{figure*}[t]
\centering
\includegraphics[width=0.99\textwidth]{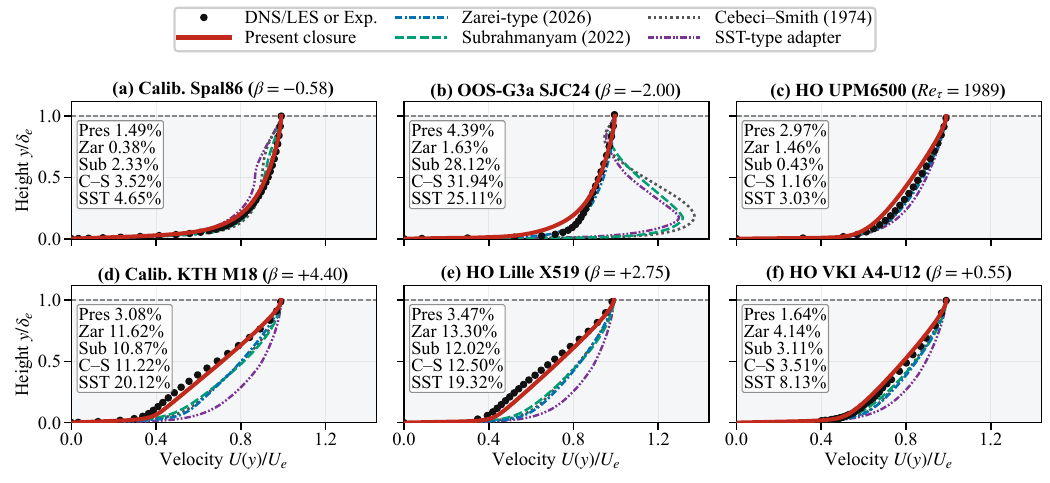}
\caption{Converged ($N=880$) $U(y)$ across FPG, ZPG, and APG cases (all 132 in Supplemental Figs.~S5--S8, Table~S-II, (a,d): cal., (b): OOS-G3a NASA SJC24~\cite{Spalart2024} IDX191 [$|\Pi_g|=0.0398$], (c): HO Madrid [UPM] ZPG~\cite{Sillero2013} [$\mathit{Re}_\theta=6500$, $\mathit{Re}_\tau=1989$], (e,f): HO): data, present, Zarei-type~\cite{Zarei2026b}, Subrahmanyam~\cite{Subrahmanyam2022}, Cebeci--Smith (C--S)~\cite{Cebeci1974}, SST-type~\cite{Menter1994} (insets: $U$ root-mean-square [RMS] $\%$).}
\label{fig:velocity}
\end{figure*}

\emph{Formulation.}---In spanwise-homogeneous TBLs, shear relates to $U'(y)$ via $\mu$ and $\mu_t = \rho\nu_t$~\cite{Prandtl1925,Pope2000}.
\begin{equation}
\tau(y) = \mu\frac{\mathrm{d}U}{\mathrm{d}y} - \rho\overline{u'v'}(y) = \bigl[\mu + \mu_t(y)\bigr]\,\frac{\mathrm{d}U}{\mathrm{d}y}.
\label{eq:fluid_shear}
\end{equation}
Linearized beam-column bending on $\eta=y/\delta_e\in [0, 1]$~\cite{Love1927} motivates $k_{\mathrm{sh}}(y)U''(y)+\lambda U(y)=k_{\mathrm{sh}}(y)\mathcal{F}_{\mathrm{base}}(y)$, with $\lambda$ and momentum-transfer scale $k_{\mathrm{sh}}(y)$ ($[L^2]$, Supplemental Table~S-I). Modulus $E$ cancels, and $d(y) = 2[\ell_* + \ell_t(y)]$ ($\ell_* = \nu/u_* > 0$) sets $d(0) = 2\ell_* > 0$ (Supplemental Sec.~I.A), uniting van Driest damping~\cite{VanDriest1956}, $\kappa y$ ($\kappa = 0.41$), and $\tanh$ saturation. Log-layer $U'' = -u_\tau/(\kappa y^2)$ motivates $k_{\mathrm{sh}} \propto d^2\ln(\mathrm{e} + c_{\ln}\ell_t/\ell_*)$ ($d^2 \propto I/A$), damped by $\mathrm{e}^{-\psi_w\eta^{p_w}}$~\cite{Klebanoff1955,Coles1956,Nagib2007}.

Dimensional analysis~\cite{Buckingham1914} gives $\mathit{Re}_\delta \equiv U_e\delta_e/\nu$ and $\Pi_g \equiv \delta_e g_x/U_e^2$. Blending $\tau_w/\rho$ with $u_p = (\nu|g_x|)^{1/3}$~\cite{Stratford1959,Nickels2004,Duprat2011} sets inner scale $u_*$.
\begin{equation}
u_* \equiv \Bigl[(\tau_w/\rho)^2 + (1.2u_p^2)^2 + (\nu/\delta_e)^4\Bigr]^{1/4}.
\label{eq:invariants}
\end{equation}
Define $\ell_* = \nu/u_*$, $y^* = y/\ell_*$, $\xi = y^*/7.5$, $\mathit{Re}_* = \delta_e/\ell_*$, $\pi_p = g_x\nu/u_*^3$, $\chi_* = \ln(\mathrm{e} + \mathit{Re}_*/\mathit{Re}_{\psi,0})/\ln(\mathrm{e} + \mathit{Re}_{\tau,\mathrm{ref}}/\mathit{Re}_{\psi,0})$, and $M_w(\Pi_g) = M_{\max}\tanh(c_M\Pi_g/M_{\max})$. With $d(y) = 2(\ell_* + \ell_t)$, the BVP reads
\begin{equation}
\left\{
\begin{aligned}
&U''(y) + \frac{\lambda}{k_{\mathrm{sh}}(y)}U = \frac{g_x}{\nu}(1 - c_\xi\xi^2)\mathrm{e}^{-\xi^2} + \frac{u_* M_w\phi_w}{\delta_e^2}, \\
&\ell_t(y) = c_{\mathrm{out}}\delta_e\tanh\!\left(\frac{\kappa y}{c_{\mathrm{out}}\delta_e}\right)\bigl(1 - \mathrm{e}^{-y^*/A_{\mathrm{eff}}^+}\bigr)^2, \\
&A_{\mathrm{eff}}^+(\pi_p) = A^+\exp\!\left[-s_A\tanh\!\left(\frac{c_N A^+\pi_p}{s_A}\right)\right], \\
&k_{\mathrm{sh}}(y) = d(y)^2\ln\!\left(\mathrm{e} + c_{\ln}\frac{\ell_t}{\ell_*}\right)\bigl(1 + c_{\mathrm{sub}}\mathrm{e}^{-\xi^2}\bigr)\mathrm{e}^{-\psi_w\eta^{p_w}}, \\
&\psi_w = \psi_{\mathrm{ref}} + c_{\psi,\mathit{Re}}\ln\chi_* + c_\psi\tanh(\Pi_g/\Pi_{g,0}), \\
&U(0) = 0, \quad U(\delta_e) = U_{\mathrm{edge}}, \quad U'(\delta_e) = 0.
\end{aligned}
\right.
\label{eq:full_rod}
\end{equation}

\begin{table*}[t]
\caption{Station-averaged errors ($\%$, $N=880$, Coles--Fernholz root) on 132 quasi-equilibrium Scheme-A cases (57 DNS/LES include 11 calibration cases, $57/57$ and $132/132$ converged, $55/57$ and $117/132$ for Baldwin--Lomax [B--L]). Present uses 22 parameters (32 with Eq.~\eqref{eq:wmles}). Wallin--Johansson shares the SST-type driver. Rows ([*]) require profile integrals $(H_{12}, \mathit{Re}_\theta)$ (3 and 7 fixed constants, 0 refit) for $C_f$ only.}
\label{tab:models}
\begin{ruledtabular}
\scriptsize
\begin{tabular}{llcccccccccc}
 & & \multicolumn{7}{c}{In-scope DNS/LES (57 cases, 11 DBs, $\%$)} & \multicolumn{3}{c}{Exp.\ (75) \& All (132)} \\
\cline{3-9}\cline{10-12}
Model & Type (par.) & $u_\tau$ [Med.] & $U$ [Med.] & $-\overline{u'v'}$ & $\overline{u'^2}$ & $\overline{v'^2}$ & $\overline{w'^2}$ & $k$ & Exp $u_\tau$ & All $u_\tau$ & All $U$ \\
\hline
\textbf{Present closure} & \textbf{BVP (22)} & $\mathbf{3.27}$ [$\mathbf{2.87}$] & $\mathbf{2.44}$ [$1.82$] & $\mathbf{10.90}$ & $\mathbf{10.35}$ & $\mathbf{13.10}$ & $13.76$ & $\mathbf{10.69}$ & $\mathbf{2.72}$ & $\mathbf{2.96}$ & $3.28$ \\
Subrahmanyam~\cite{Subrahmanyam2022} & Mix.\ len.\ (5) & $5.61$ [$4.52$] & $3.87$ [$2.77$] & $18.70$ & $28.51$ & $27.11$ & $17.04$ & $21.48$ & $2.77$ & $4.00$ & $\mathbf{2.70}$ \\
Cebeci--Smith~\cite{Cebeci1974} & 2-layer (4) & $6.14$ [$3.19$] & $3.94$ [$2.53$] & $15.69$ & $27.23$ & $32.30$ & $14.10$ & $18.90$ & $4.43$ & $5.17$ & $2.94$ \\
Zarei-type~\cite{Zarei2026b} & Composite (5) & $8.48$ [$3.31$] & $3.82$ [$\mathbf{1.71}$] & --- & --- & --- & --- & --- & $3.40$ & $5.59$ & $2.81$ \\
Prandtl--van Driest~\cite{Prandtl1925,VanDriest1956} & Mix.\ len.\ (3) & $8.03$ [$4.98$] & $4.40$ [$2.35$] & $14.24$ & $26.41$ & $35.81$ & $13.06$ & $17.40$ & $6.75$ & $7.30$ & $3.60$ \\
Baldwin--Lomax~\cite{Baldwin1978} & Alg.\ (6) & $8.37$ [$4.87$] & $5.37$ [$3.13$] & $14.20$ & $26.50$ & $35.57$ & $12.13$ & $17.58$ & $5.89$ & $7.06$ & $4.53$ \\
Spalart--Allmaras~\cite{Spalart1994} & 1-eq.\ (8) & $11.17$ [$7.01$] & $6.89$ [$4.98$] & $13.32$ & $25.62$ & $38.28$ & $\mathbf{11.86}$ & $16.47$ & $8.87$ & $9.86$ & $6.24$ \\
SST-type~\cite{Menter1994} & $k$ adapter & $22.20$ [$14.97$] & $5.97$ [$2.77$] & $15.78$ & $22.04$ & $52.30$ & $15.71$ & $11.36$ & $14.87$ & $18.04$ & $4.55$ \\
Wallin--Johansson~\cite{Wallin2000} & EARSM & $22.20$ [$14.97$] & $5.97$ [$2.77$] & $14.08$ & $15.23$ & $20.75$ & $15.71$ & $11.36$ & $14.87$ & $18.04$ & $4.55$ \\
\hline
Ludwieg--Tillmann~\cite{Ludwieg1950} & $C_f$ law (0) [*] & $2.80$ [$1.42$] & --- & --- & --- & --- & --- & --- & $3.79$ & $3.36$ & --- \\
Drela--Giles~\cite{Drela1987} & $C_f$ law (0) [*] & $4.14$ [$3.32$] & --- & --- & --- & --- & --- & --- & $2.99$ & $3.49$ & --- \\
\end{tabular}
\end{ruledtabular}
\end{table*}

\begin{figure*}[t]
\centering
\includegraphics[width=0.99\textwidth]{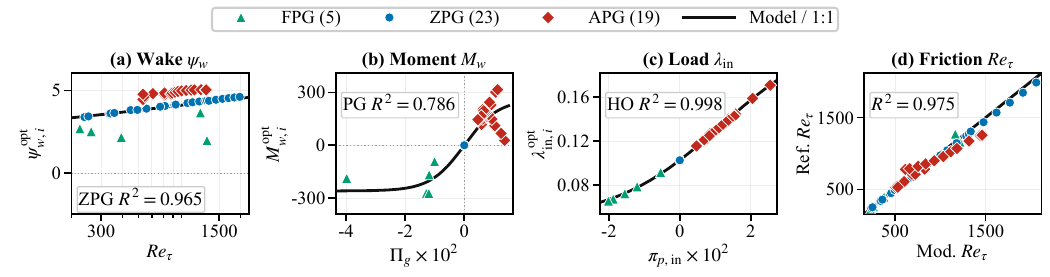}
\caption{Diagnostic per-station fits ($N=880$, $N_{\mathrm{in}}=200$, $1:1$ $R^2$ against fitted formulas) and forward $\mathit{Re}_\tau$ across 47 core stations: (a)~$\psi_{w,i}^{\mathrm{opt}}$, (b)~$M_{w,i}^{\mathrm{opt}}$, (c)~$\lambda_{\mathrm{in},i}^{\mathrm{opt}}$, (d)~predicted vs.\ reference $\mathit{Re}_\tau$.}
\label{fig:scaling}
\end{figure*}

With $\phi_w(y^*,\eta)$ (Supplemental Eq.~(S6)) and no $\mathit{Re}_\tau\to\infty$ claim, $\psi_w$ keeps ZPG slopes $\mathrm{d}U_e^+/\mathrm{d}(\ln\mathit{Re}_\tau)$ at $2.42$--$2.57$ on $\mathit{Re}_\tau\in [1.74\times 10^3, 1.24\times 10^5]$ ($2.60$ at $1.01\times 10^6$, Supplemental Fig.~S1(c), Table~S-VI). On $N=880$ two-sided nodes (Supplemental Eq.~(S7)), $\mathcal{O}(N)$ solves pair inner Brent on $U'(\delta_e)=0$ ($\lambda<\lambda_{1,\mathrm{Dir}}$) with a 121-point $u_\tau$ scan and cubic outer Brent on $\nu U'(0)=\tau_w/\rho$. Grids $N\in \{220, 440, 880, 1760\}$ give $(4.59\%, 2.25\%)$ on 47 cases ($0.0012\%$ $u_\tau$ shift at $1760$). Equation~\eqref{eq:full_rod} gives $U''(0)=g_x/\nu$, and $U'''(0)=-\lambda U'(0)/k_{\mathrm{sh}}(0)$ gives $|c_3|\approx 1.5\times 10^{-3}$ ($<0.62\%$ $U^+$ shift on $y^+\le 2$).

\emph{Diagnostic stress template and near-wall model.}---Solved $(u_\tau, U, A_{\mathrm{eff}}^+)$ with $\ell_{t,\nu}(y)$ at $y^+=y/\ell_\nu$ ($\ell_\nu=\nu/u_\tau$) diagnoses 3D stresses via a template combining elliptic relaxation~\cite{Durbin1991}, attached-eddy integration~\cite{Townsend1976,Marusic2019}, APG production~\cite{Gungor2022}, and wall reflection~\cite{Gibson1978}.
\begin{equation}
\left\{
\begin{aligned}
&\bigl[1 - \partial_y(\ell_d^2\partial_y)\bigr]\tilde{W}(y) = W_{\mathrm{src}}(y), \quad -\overline{u'v'} = \mathrm{sgn}(U')\tilde{W}, \\
&\mathcal{I}_{\mathrm{AE}}(y) = \int_y^{\delta_e} \tilde{\tau}_{\mathrm{act}}(h)(1 - h/\delta_e)\,\frac{\mathrm{d}h}{\sqrt{h^2 + y_{\mathrm{ae}}^2}}, \\
&\overline{u'^2}(y) = C_{uu,0}f_u\tilde{\tau}_{\mathrm{act}} + A_{uu}f_{\mathrm{ae}}\mathcal{I}_{\mathrm{AE}}(y) + C_s\frac{4\nu|U'|\tilde{W}}{\tilde{\tau}_{\mathrm{tot}}}, \\
&\overline{w'^2}(y) = C_{ww}(\eta)f_w\tilde{\tau}_{\mathrm{act}} + A_{ww}f_{\mathrm{ae}}\mathcal{I}_{\mathrm{AE}}(y), \\
&\overline{v'^2}(y) = \max\!\left[C_{vv}(\eta)f_v\tilde{W}(y),\, 1.05\,\tilde{W}(y)^2/\overline{u'^2}(y)\right],
\end{aligned}
\right.
\label{eq:stresses}
\end{equation}
Here $\tilde{W}(0)=\tilde{W}(\delta_e)=0$, $\ell_d=c_d\ell_{t,\nu}(1-\eta)$, $\tilde{\tau}_{\mathrm{tot}}=\nu|U'|+\tilde{W}$, $\tilde{\tau}_{\mathrm{act}}=\nu|U'|\mathrm{e}^{-(y^+/35)^2}+\tilde{W}$, and $y_{\mathrm{ae}}=30\ell_\nu$ (Supplemental Eqs.~(S8)--(S9)). On $0.40\le\eta\le 0.90$ and $y^+\ge 35$ ($y_{\min}^+=91.7$ on 47 cases), $C_{vv}f_v\le 1.368 < 1.370\le C_{ww}f_w$, $1.05/(C_{uu,0}f_u)\le 0.569$, $C_{ww}f_w<C_{uu,0}f_u$, and $A_{ww}<A_{uu}$ enforce $\overline{u'^2}>\overline{w'^2}>\overline{v'^2}$ for $\tilde{W}>0$, so outer $\overline{v'^2}>\overline{w'^2}$ crossovers ($38/47$ DNS/LES) cannot be represented. An M-matrix gives $\tilde{W}\ge 0$, and order-preserving floors (Supplemental Sec.~I.B) give $(\overline{u'^2}, \overline{w'^2}, -\overline{u'v'}, \overline{v'^2})=\mathcal{O}(y^2, y^2, y^5, y^6)$ vs.\ continuity $\mathcal{O}(y^2, y^2, y^3, y^4)$.

\begin{figure*}[t]
\centering
\includegraphics[width=0.99\textwidth]{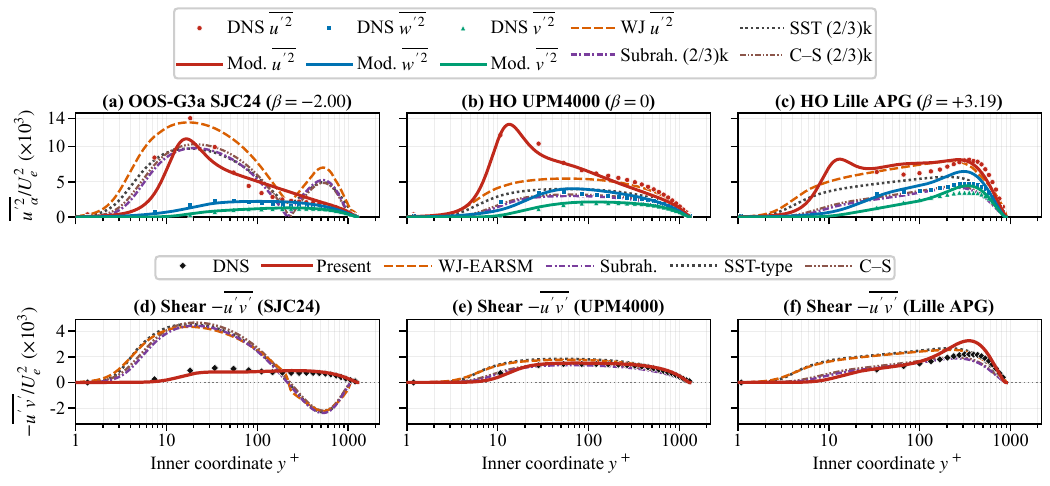}
\caption{Converged ($N=880$) stresses on OOS-G3a SJC24 FPG ($\beta=-2.00$, $\mathit{Re}_\tau=1273$), HO UPM4000 ZPG ($\mathit{Re}_\tau=1307$), and HO Lille APG ($\beta=+3.19$, $\mathit{Re}_\tau=900$, station X310) cases: (a--c)~normal stresses and (d--f)~$-\overline{u'v'}/U_e^2$ vs.\ DNS, Wallin--Johansson (WJ) EARSM~\cite{Wallin2000}, Subrahmanyam~\cite{Subrahmanyam2022}, SST-type~\cite{Menter1994}, and C--S~\cite{Cebeci1974}.}
\label{fig:stresses}
\end{figure*}

For WMLES ($\delta_e$ unknown), define $u_{\mathrm{in}}=[(\tau_w/\rho)^2+(c_p u_p^2)^2+(0.25\nu/y_1)^4]^{1/4}$, $\ell_{\mathrm{in}}=\nu/u_{\mathrm{in}}$, $y_{\mathrm{in}}^*=y/\ell_{\mathrm{in}}$, $\xi_{\mathrm{in}}=y_{\mathrm{in}}^*/7.5$, and $\pi_{p,\mathrm{in}}=g_x\nu/u_{\mathrm{in}}^3$ on $[0, y_1]$. The regularized $\tau_w\le 0$ initial-value problem (IVP)~\cite{Coleman2017,Coleman2018,Kim2026} (Supplemental Eq.~(S10)) reads
\begin{equation}
\left\{
\begin{aligned}
&U''(y) + \frac{\lambda_{\mathrm{in}}}{k_{\mathrm{in}}(y)}U = \frac{g_x}{\nu}(1 - \tilde{c}_\xi\xi_{\mathrm{in}}^2)\mathrm{e}^{-\xi_{\mathrm{in}}^2} + c_w\gamma_{p,\mathrm{in}}\phi_{\mathrm{in}}, \\
&\lambda_{\mathrm{in}}(\pi_{p,\mathrm{in}}) = \lambda_{0,\mathrm{in}}\exp\!\left[\tilde{s}_\lambda\tanh(c_\lambda\pi_{p,\mathrm{in}}/\tilde{s}_\lambda)\right], \\
&U(0) = 0, \qquad U'(0) = \tau_w/\mu.
\end{aligned}
\right.
\label{eq:wmles}
\end{equation}
On $N_{\mathrm{in}}=200$ nodes, Eq.~\eqref{eq:wmles} marches in $\mathcal{O}(N_{\mathrm{in}})$, and a 700-point $[-4\tau_{\mathrm{sc}}, 25\tau_{\mathrm{sc}}]$ scan with Brent gives single sign changes on $3{,}672/3{,}672$ samples ($\approx 0.03\%$ log-layer RMS shift at $N_{\mathrm{in}}=400$, 33 Lean~4 checks in Supplemental Sec.~III).

\begin{table}[t]
\caption{Offline WMLES $\tau_w$ RMS errors ($\%$, $N_{\mathrm{in}}=200$, medians bracketed, $3{,}180$ nodes in B [$y^+\in [5,30)$] and L [$[30,150]$], $492$ in Supplemental Table~S-V): Duprat \emph{et al.}\ (Dup11)~\cite{Duprat2011}, Cabot--Moin (Cab--S)~\cite{Cabot2000}, Spalding (Spald)~\cite{Spalding1961}, and Prandtl--van Driest (Pr--vD)~\cite{Prandtl1925,VanDriest1956} (Cab--S $=$ Pr--vD at $p^+=0$).}
\label{tab:wmles}
\begin{ruledtabular}
\scriptsize
\begin{tabular}{lccccc}
Subset (pts) & Dup11 & Cab--S & Spald & Pr--vD & \textbf{Present} \\
\hline
ZPG HO, B (338) & $1.88$ & $2.09$ & $5.42$ & $2.09$ & $\mathbf{1.77}$ [$0.70$] \\
APG cal, B (143) & $10.65$ & $13.89$ & $5.04$ & $7.53$ & $\mathbf{2.97}$ [$2.09$] \\
APG HO, B (247) & $6.71$ & $8.58$ & $\mathbf{1.08}$ & $3.95$ & $2.51$ [$1.42$] \\
FPG HO, B (32) & $21.56$ & $12.07$ & $10.49$ & $7.45$ & $\mathbf{2.46}$ [$2.08$] \\
\hline
ZPG HO, L (872) & $4.12$ & $\mathbf{1.57}$ & $3.68$ & $\mathbf{1.57}$ & $2.90$ [$2.67$] \\
APG cal, L (309) & $16.80$ & $29.67$ & $9.46$ & $12.54$ & $\mathbf{2.66}$ [$1.75$] \\
APG HO, L (1173) & $12.00$ & $21.59$ & $5.57$ & $8.53$ & $\mathbf{4.94}$ [$3.43$] \\
FPG HO, L (66) & $46.32$ & $25.33$ & $11.92$ & $9.30$ & $\mathbf{6.86}$ [$5.58$] \\
\end{tabular}
\end{ruledtabular}
\end{table}

\emph{Validation, applicability, and high-$\mathit{Re}_\tau$ behavior.}---On 55 HO Scheme-C DNS/LES cases, mean $u_\tau$ error ($5.91\%$, median $3.17\%$) is the lowest of nine models ($6.75\%$--$22.06\%$) but not significantly below Subrahmanyam ($7.72\%$, paired $-1.80$ percentage points [pp], database-clustered $95\%$ confidence interval [CI] $[-3.29, +0.12]$ pp) or C--S ($6.75\%$, median $3.22\%$, CI $[-2.57, +0.75]$ pp). On 59 HO Scheme-D cases ($12.84\%$, median $3.41\%$, with Case~E), it is significantly below Subrahmanyam ($17.35\%$, $-4.51$ pp, CI $[-9.97, -0.27]$ pp) and comparable to C--S ($17.52\%$, median $3.33\%$, CI $[-11.62, +0.41]$ pp), while including the 12 calibration cases gives $5.32\%$ (67) and $11.10\%$ (71). Held-out $U$ errors ($3.59\%, 4.20\%$) match both baselines, and 55-case $\overline{u'^2}$ ($10.38\%$) and $\overline{v'^2}$ ($16.66\%$) errors are $1.9$--$2.6$ and $1.8$--$3.7$ times smaller than $\frac{2}{3}k$ adapters ($20.16\%$--$26.87\%$, $30.12\%$--$62.06\%$), whereas $-\overline{u'v'}$ ($17.17\%$) and $\overline{w'^2}$ ($16.59\%$) exceed C--S, Pr--vD, B--L, and Spalart--Allmaras ($53/55$, $13.30\%$--$15.70\%$ and $11.45\%$--$12.91\%$, Supplemental Sec.~II). Conversely, on 135 Scheme-C/D wind-tunnel cases, $(u_\tau, U)$ errors ($7.89\%$ [median $4.73\%$], $5.44\%$) exceed Subrahmanyam ($5.11\%, 2.86\%$, CIs $[+1.69, +4.45]$ and $[+1.30, +6.68]$ pp) and C--S ($5.01\%, 3.09\%$, CIs $[+0.64, +7.46]$ and $[+0.94, +6.86]$ pp), including across 19 oil-film, Preston-tube, and wall-slope stations ($14.97\%$ vs.\ $10.01\%, 6.18\%$), from high-$\mathit{Re}_\tau$ overlap drift and PG lag. Pooled $(u_\tau, U)$ means on 202 Scheme-C ($7.04\%, 4.72\%$) and 206 Scheme-D ($9.00\%, 4.87\%$) cases and HO $u_\tau$ means ($7.32\%$ on 190, $9.40\%$ on 194) do not differ significantly from either baseline (Supplemental Sec.~II, Table~S-X).

On Scheme~A (Fig.~\ref{fig:velocity}, Table~\ref{tab:models}), 46-case HO DNS/LES $u_\tau$ error ($3.50\%$, median $2.95\%$, $3.27\%$ on all 57) leads the nine models and is comparable to Subrahmanyam ($5.48\%$, CI $[-4.11, +0.03]$ pp) and C--S ($5.18\%$, CI $[-5.54, +0.12]$ pp). Full 132-case $u_\tau$ error is $2.96\%$ (median $2.63\%$, cluster standard error $0.42\%$, CI $[2.44\%, 3.90\%]$, equal-database [DB] $3.12\%$, leave-one-DB-out $0.31\%$), with $(3.01\%, 3.43\%)$ on 121 HO cases ($67/75$ tunnel $u_\tau$ from fits~\cite{Chauhan2009,Marusic2015,Vallikivi2015,Zingale2026}), while Subrahmanyam, C--S, and stress-free Zarei-type give $2.70\%$--$2.94\%$ $U$ RMS ($3.28\%$ Present). Given $(H_{12}, \mathit{Re}_\theta)$, Ludwieg--Tillmann ($3.36\%$, CI $[-1.80, +1.81]$ pp) and Drela--Giles ($3.49\%$, $[-1.77, +1.02]$ pp) match 132-case $u_\tau$ and stay at $4.09\%$ and $2.18\%$ (vs.\ $15.10\%$ Present) on 77 OOS-G4 cases for scalar $C_f$. Across 209 G1--G3 cases, signed $u_\tau$ error tracks $\mathcal{L}_H$ at $r=+0.949$ ($R^2=0.901$, $r=+0.947$ on 135 experiments, $+0.945$ on OOS-G4) while fitted $U(\psi_{w,i}^{\mathrm{opt}})$ averages $3.92\%$ ($4.74\%$ on OOS-G4). On Melbourne ($\mathit{Re}_{\tau,99}\le 10{,}516$)~\cite{Marusic2015} and Princeton ($\le 72{,}541$)~\cite{Vallikivi2015} ZPG tunnels, $\psi_w$ keeps mean $u_\tau$ differences at $2.74\%$ and $2.67\%$, whereas $U$ RMS grows from $3.15\%$ to $8.32\%$ ($6.21\%$ mean) and $3.90\%$ to $14.04\%$ ($9.41\%$). In the coupled BVP with $d^2\ln(\mathrm{e}+c_{\ln}\ell_t/\ell_*)$ stiffness and $\mathrm{e}^{-\psi_w\eta^{p_w}}$ wake matching, reference-scaled overlap slope $\Xi=\allowbreak y^+\,\mathrm{d}U^+/\allowbreak\mathrm{d}y^+$ drops below $\kappa^{-1}=\allowbreak 2.44$ ($2.47\to\allowbreak 1.07$ at $y^+=300$, $2.35\to\allowbreak 1.05$ solved), offset in $0.990\,U_e^+$ by outer-wake steepening (Supplemental Fig.~S1(d), Table~S-VI).

For $|\mathcal{L}_H|_{\max}\in\allowbreak [0.06, 0.14]$ ($99$--$139$ cases), combined $u_\tau$ spans $2.56\%$--$3.24\%$ (Supplemental Sec.~II, Fig.~S4(c)). On reversed-flow DNS~\cite{Coleman2018} and CPQS17 C3000a ($C_{f,w}=\allowbreak -2.16\times 10^{-5}$)~\cite{Coleman2017}, Eq.~\eqref{eq:wmles} predicts negative shear on $23/23$ and $13/13$ nodes ($|\Delta C_f|$ RMS $\le\allowbreak 1.07\times 10^{-4}$). On 47 core ($R^2_{1:1}=\allowbreak 0.975$, Fig.~\ref{fig:scaling}(d)) and 53 archived cases, $(u_\tau, U)$ errors are $(4.59\%, 2.25\%)$ and $(6.99\%, 3.62\%)$, with $(9.88\%, 3.40\%)$ in four-fold cross-validation (Supplemental Tables~S-III and S-VII). At SJC24 IDX191 (Fig.~\ref{fig:velocity}(b)), eddy-viscosity models overshoot $U_e$ by $29.8\%$--$37.2\%$, whereas Zarei-type ($1.63\%$ $U$) and Eq.~\eqref{eq:full_rod} ($4.39\%$ $U$, $-8.34\%$ $u_\tau$) stay monotone. At VKI A4-U12~\cite{Zingale2026} (Fig.~\ref{fig:velocity}(f)), $U$ RMS is $1.64\%$ vs.\ $3.11\%$--$8.13\%$. Setting $M_w\equiv 0$ raises 121-HO $u_\tau$ error from $3.01\%$ to $5.18\%$ and SJC24 FPG $u_\tau$ from $6.53\%$ to $20.02\%$ (Lille APG $11.12\%\to\allowbreak 10.38\%$).

In Fig.~\ref{fig:scaling}(a--c), $R^2_{1:1}$ is $0.965$ on ZPG $\psi_{w,i}^{\mathrm{opt}}$, $0.786$ on 24 PG $M_{w,i}^{\mathrm{opt}}$, and $0.998$ on 35 HO $\lambda_{\mathrm{in},i}^{\mathrm{opt}}$. In Fig.~\ref{fig:stresses}, WJ EARSM misses ZPG/APG $y^+\approx 15$ $\overline{u'^2}$ peaks [Fig.~\ref{fig:stresses}(b,c)] while closer to SJC24 peak $\overline{u'^2}$ ($5.0\%$ vs.\ $21.5\%$ underprediction) [Fig.~\ref{fig:stresses}(a)] before shear reversal [Fig.~\ref{fig:stresses}(d)]. In APGs, Eq.~\eqref{eq:stresses} underpredicts outer $k$ peaks by $7.6\%$--$39.1\%$ on KTH and shifts on Lille from $+66.3\%$ to $-26.1\%$. Equation~\eqref{eq:wmles} leads six Table~\ref{tab:wmles} windows ($4.94\%, 6.86\%$ in HO APG/FPG log layers).

\emph{Conclusions.}---A frozen second-order closure in $(\mathit{Re}_\delta, \Pi_g)$ predicts $\tau_w$, $U(y)$, and a 3D Reynolds-stress template from $(U_e, \delta_e, g_x, \nu)$ across moderate FPG/ZPG/APG TBLs, paired with a $\tau_w\le 0$ WMLES IVP. Across HO DNS/LES cohorts, it achieves the lowest mean $u_\tau$ error of the four-input models (significantly below Subrahmanyam on integral-free Scheme~D, comparable to C--S), while on HO Scheme~C it gives $1.8$--$3.7$ times smaller $\overline{u'^2}$ and $\overline{v'^2}$ errors than $\frac{2}{3}k$ adapters without improving $-\overline{u'v'}$ or $\overline{w'^2}$ over eddy-viscosity laws. Larger wind-tunnel errors (from coupled-BVP high-$\mathit{Re}_\tau$ overlap flattening, $\Xi\to 1.05$, and PG lag) leave pooled Scheme-C and Scheme-D $u_\tau$ means showing no significant difference from algebraic baselines, while signed $u_\tau$ error tracks shape-factor lag ($r=+0.949$ across G1--G3 cases). A companion study~\cite{Gao2026JFM} retains the frozen full-layer core and adjoins $(\theta, \delta^*)$ constraints for transitional, non-equilibrium, and separated flows, leaving high-$\mathit{Re}_\tau$ overlap scaling and unsteady WMLES coupling for future work.

\begin{acknowledgments}
This work was supported by the National Natural Science Foundation of China (Grant No.~12425208). Standardized raw profiles across all 25 archives, frozen parameter and evaluation ledgers, Python verification scripts, and machine-checked Lean~4 proofs are archived in the Supplemental Material package~\cite{SuppMat}. During November--December 2026, the author used AI agents under the author's direction to assist with English copy-editing, literature and consistency cross-checking, Python script refactoring, and Lean~4 (\texttt{v4.15.0}) proof-script checking, supplying only the author's draft files and public benchmark metadata. No generative AI system was used to generate or alter benchmark data, and all equations, numerical results, and scientific conclusions were verified and approved by the author.
\end{acknowledgments}

\bibliographystyle{apsrev4-2}
\bibliography{references}

\newcount\arxivsupppg
\AddToHook{enddocument/afterlastpage}{%
  \begingroup
  \pdfhorigin=0bp\pdfvorigin=0bp\pdfpagewidth=612bp\pdfpageheight=792bp
  \arxivsupppg=1\pdfximage{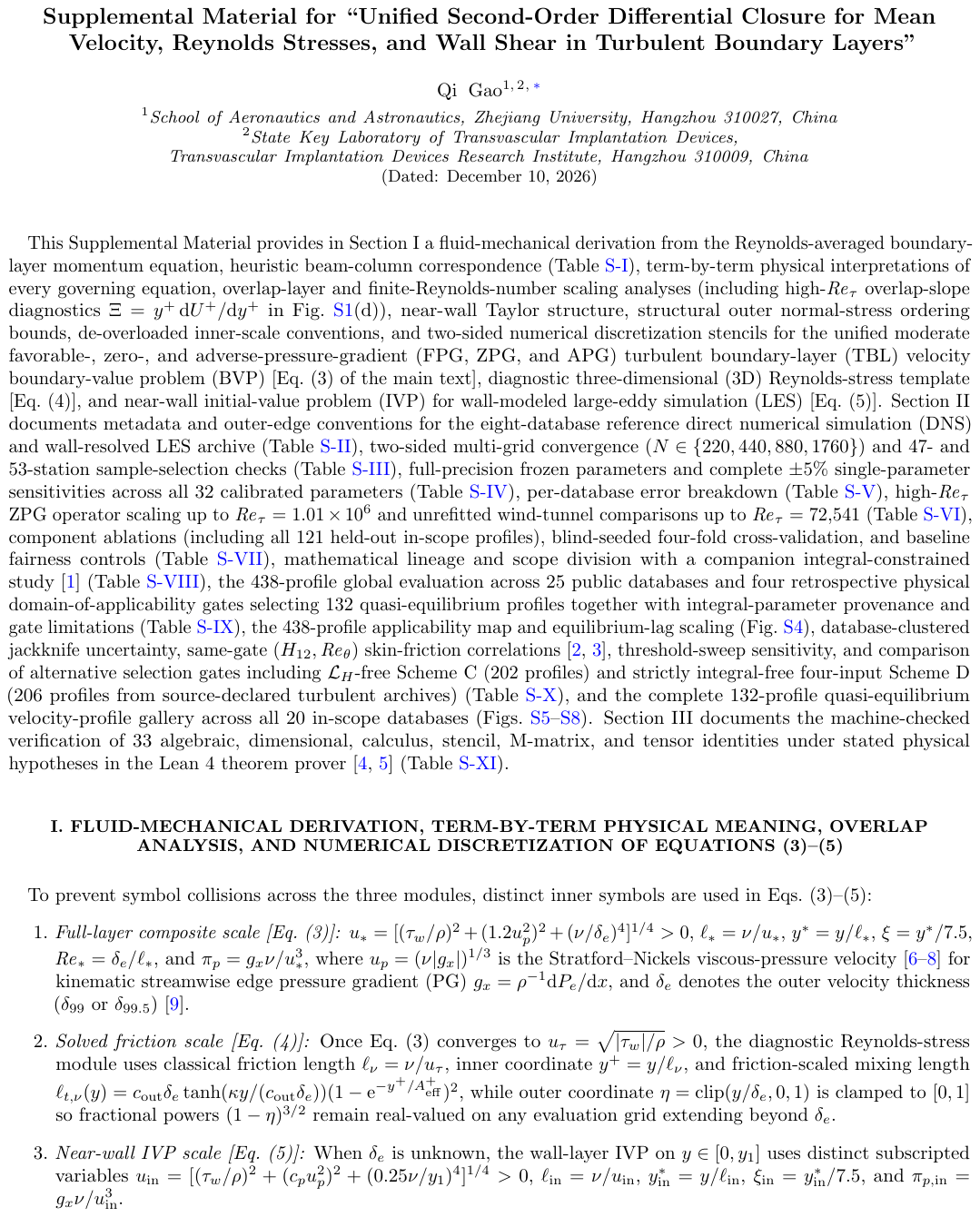}\edef\arxivsuppmax{\the\pdflastximagepages}%
  \loop\pdfximage page \the\arxivsupppg {supplement_pages.pdf}\shipout\hbox{\pdfrefximage\pdflastximage}%
  \ifnum\arxivsupppg<\arxivsuppmax\advance\arxivsupppg by 1\repeat
  \endgroup
}
\end{document}